\documentclass[11pt]{article}

\usepackage[letterpaper,margin=1in]{geometry}
\usepackage{amsmath,amssymb,amsthm,mathtools}
\usepackage{booktabs,array}
\usepackage{microtype}
\usepackage{setspace}
\usepackage{needspace}
\usepackage{enumitem}
\usepackage[round,authoryear]{natbib}
\usepackage[colorlinks=true,allcolors=blue]{hyperref}
\allowdisplaybreaks
\theoremstyle{plain}
\newtheorem{theorem}{Theorem}
\newtheorem{lemma}{Lemma}
\newtheorem{proposition}{Proposition}
\newtheorem{corollary}{Corollary}
\theoremstyle{definition}
\newtheorem{example}{Example}
\theoremstyle{remark}
\newtheorem{remark}{Remark}

\newcommand{\R}{\mathbb{R}}
\newcommand{\Z}{\mathbb{Z}}
\newcommand{\suc}{\mathrel{\succcurlyeq}}
\newcommand{\succp}{\mathrel{\succ}}
\newcommand{\ind}{\mathrel{\sim}}

\newcolumntype{P}[1]{>{\raggedright\arraybackslash}p{#1}}

\title{Extensive social choice without Pareto\thanks{%
We thank Toyotaka Sakai for helpful comments. This work was supported by JST SPRING Grant Number JPMJSP2123 (Doi) and JSPS KAKENHI Grant Number 24K16338 (Okamoto).}}

\author{%
Ryoga Doi\thanks{\protect\raggedright Graduate School of Economics, Keio University. Email: \texttt{doiryouga@keio.jp}.}
\and
Noriaki Okamoto\thanks{\protect\raggedright Department of Economics, Meiji Gakuin University. Email: \texttt{nokamoto@eco.meijigakuin.ac.jp}.}}

\date{\today}

\begin{document}

\maketitle

\begin{abstract}
We study social welfare functions in the extensive-measurement models of \citet{Nebel2024} without Pareto or non-imposition. Nebel weakens Arrow's independence of irrelevant alternatives (IIA) by allowing society to consider how individuals rank all finite concatenations of the two alternatives being compared. He calls this weaker condition Ratio IIA. In the fixed-population model, we show that a social welfare function satisfies Ratio IIA and Extensive Social Preference if and only if it is imposed, strongly dictatorial, or strongly inversely dictatorial. In particular, we show that if society strictly prefers one alternative to another at every profile, then the entire social ordering is independent of the profile. Finally, we extend our characterization to Nebel's variable-population model with interpersonal comparisons. We show that a generalized social welfare function satisfies Interpersonal Ratio IIA and Extensive Social Preference if and only if it is imposed or signed weighted utilitarian.
\end{abstract}


\section{Introduction}\label{sec:intro}

\citet{Arrow1963} showed that if a social welfare function satisfies unrestricted domain, independence of irrelevant alternatives (IIA), and Weak Pareto, then it is dictatorial. \citet{Murakami1968} and \citet{Wilson1972} studied social choice without Weak Pareto. \citet{Murakami1968} showed that if a social welfare function satisfies unrestricted domain, IIA, and strict non-imposition, then it is either dictatorial or inversely dictatorial. \citet{Wilson1972} showed that if a social welfare function satisfies unrestricted domain, IIA, and weak non-imposition, then it is null, dictatorial, or inversely dictatorial. He also showed that, with unrestricted domain and IIA alone, society may strictly prefer one alternative to another at every profile while changing its ranking of a different pair across profiles. \citet{MosselTamuz2012} provided a complete characterization of social welfare functions satisfying unrestricted domain and IIA.

\citet{Cato2012} revisited the approach of \citet{Murakami1968} in settings where the transitivity requirement on social preferences is relaxed. \citet{FountainSuzumura1982}, \citet{Kelsey1984}, and \citet{Campbell1990} studied social choice without Pareto in other settings. \citet{Campbell1992} considered a private-goods economy with finitely many individuals, classical individual preferences, and continuous social preferences. He showed that a social welfare function satisfies Arrow's IIA if and only if it is constant, strongly dictatorial, or strongly inversely dictatorial.

We study social choice without Pareto in the fixed-population model of \citet{Nebel2024}. In this model, there are at least three basic alternatives called \emph{atoms}. Each alternative is a finite concatenation of atoms. Each individual's preferences admit an additive utility representation. That is, the utility of the concatenation of any two alternatives is the sum of their utilities. The \emph{Extensive Domain} consists of all profiles of such preferences.\footnote{As \citet{Nebel2024} observes, the Extensive Domain is a \emph{saturating} preference domain in the sense of \citet{Kalai1979}. A pair of alternatives is \emph{nontrivial} if two admissible individual orderings rank the pair differently. A triple of alternatives is \emph{free} if every weak ordering of the triple extends to an admissible individual ordering. A preference domain is \emph{saturating} if there are at least two nontrivial pairs and any two nontrivial pairs can be connected by a finite sequence of pairs such that the union of each pair and the next is a free triple. By \citet[Theorem~1]{Kalai1979}, every social welfare function on a saturating preference domain satisfying Arrow's IIA and Weak Pareto is dictatorial.}

\citet{Nebel2024} weakens Arrow's IIA by allowing society to consider how individuals rank all finite concatenations of the two alternatives being compared. He calls this weaker condition \emph{Ratio IIA}. In Example~1, \citet{Nebel2024} constructs a nondictatorial social welfare function on the Extensive Domain satisfying Ratio IIA and Weak Pareto. \citet{Nebel2024} further requires social preferences to admit an additive representation at every profile. He calls this condition \emph{Extensive Social Preference}. In Theorem~3, \citet{Nebel2024} shows that a social welfare function on the Extensive Domain satisfies Ratio IIA, Weak Pareto, and Extensive Social Preference if and only if it is strongly dictatorial.

We now drop Weak Pareto without replacing it with any form of non-imposition. We ask which social welfare functions on the Extensive Domain satisfy Ratio IIA and Extensive Social Preference.

We call a social welfare function an \emph{imposed rule} if it assigns the same social ordering to every profile and that ordering admits an additive representation. In Theorem~\ref{thm:main}, we establish the following equivalence on the Extensive Domain.
\begin{equation}\label{eq:main}
\begin{gathered}
 \text{Ratio IIA}+\text{Extensive Social Preference}\\[-1mm]
 \Longleftrightarrow\\[-1mm]
 \text{imposed rule, strong dictatorship, or strong inverse dictatorship.}
\end{gathered}
\end{equation}
In particular, we show that if society strictly prefers one alternative to another at every profile, then the entire social ordering is independent of the profile (Theorem~\ref{thm:allornothing}).

To prove Theorem~\ref{thm:main}, we first use a result from our comment on Nebel's paper \citep[Theorem~1]{DoiOkamoto2026}. We say that social preferences satisfy \emph{Monotonicity} if, at every profile, the social ranking of any two alternatives remains unchanged when the same alternative is concatenated to both, either on the left or on the right. Monotonicity is one of the requirements of Extensive Social Preference. In our comment, we show that on the Extensive Domain,
\begin{equation}\label{eq:collapse}
 \text{Ratio IIA}+\text{Monotonicity of social preferences}
 \quad\Longrightarrow\quad \text{Arrow's IIA}.
\end{equation}

To prove Theorem~\ref{thm:allornothing}, we use \eqref{eq:collapse} and the \emph{Archimedean axiom}, another requirement of Extensive Social Preference. We say that social preferences satisfy the Archimedean axiom if the following condition holds at every profile. Suppose that society strictly prefers $x$ to $y$. For any two alternatives $z$ and $w$, there exists a positive integer $m$ such that society ranks $m$ copies of $x$ followed by $z$ at least as high as $m$ copies of $y$ followed by $w$.

The Archimedean axiom is essential for Theorem~\ref{thm:allornothing}. In Example~\ref{ex:lex}, we construct a social welfare function satisfying Ratio IIA and all the requirements of Extensive Social Preference except the Archimedean axiom. Society always prefers the alternative containing more copies of a particular atom. When two alternatives contain the same number of copies of that atom, society follows one individual's preferences.

The assumption that there are at least three atoms is also essential. In Example~\ref{ex:two-atoms}, we construct a social welfare function satisfying Ratio IIA and Extensive Social Preference with only two atoms $a$ and $b$. Society strictly prefers two copies of $a$ to one at every profile, but its ranking of $a$ and $b$ varies across profiles.

We next study social choice without Pareto in the variable-population model of \citet{Nebel2024}. In this model, the population may vary across alternatives, and we can compare the welfare of different individuals on a common scale. \citet{Nebel2024} defines \emph{Interpersonal Ratio IIA}, an extension of Ratio IIA that allows for interpersonal comparisons of welfare.

We call a generalized social welfare function a \emph{signed weighted utilitarian rule} if society ranks alternatives according to the weighted sum of the welfare levels of the individuals who exist in each alternative. Each individual's weight is independent of both the alternative and the profile. We allow negative weights but require at least one nonzero weight. In Theorem~\ref{thm:pop-main}, we show that a generalized social welfare function satisfies Interpersonal Ratio IIA and Extensive Social Preference if and only if it is an imposed rule or a signed weighted utilitarian rule. We also show that a rule in this classification satisfies Weak Pareto if and only if it is a weighted utilitarian rule that assigns a strictly positive weight to every individual.

In Section~\ref{sec:model}, we present the fixed-population model. In Section~\ref{sec:classification}, we prove our main theorem and its corollaries. In Section~\ref{sec:sharpness}, we examine the roles of the Archimedean axiom and the number of atoms. In Section~\ref{sec:population}, we present the variable-population model and state our second classification result, which we prove in the \hyperref[app:population]{Appendix}. In Section~\ref{sec:comparison}, we compare our results with earlier work.

\section{The model}\label{sec:model}

\subsection{Atomic alternatives and the Extensive Domain}

Let $N=\{1,\ldots,n\}$ be a finite population, with $n\geq1$. Let $X$ be a nonempty set of alternatives closed under a concatenation operation $\circ:X\times X\to X$. We assume that $\circ$ is associative, that is, $(x\circ y)\circ z=x\circ(y\circ z)$ for any $x,y,z\in X$. For any $x\in X$, define $1x=x$ and $mx=(m-1)x\circ x$ for every integer $m\geq2$. Thus, $mx$ denotes the concatenation of $m$ copies of $x$.

An alternative is an \emph{atom} if it cannot be written as the concatenation of two alternatives. Let $A\subset X$ be the set of all atoms, with $|A|\geq 3$. We call a decomposition of an alternative into finitely many atoms an \emph{atomic decomposition}. Following \citet[Section~3]{Nebel2024}, we assume that every $x\in X$ has an atomic decomposition that is \emph{unique up to order}. That is, if two sequences of atoms yield the same alternative, then one is a permutation of the other.

Let $\Z_+^{(A)}$ denote the set of functions $m:A\to\{0,1,2,\ldots\}$ such that $\{a\in A:m(a)\ne0\}$ is finite. For any $x\in X$, choose an atomic decomposition $x=a_1\circ\cdots\circ a_k$, where $k\ge1$ is an integer, and define its \emph{multiplicity vector} $\mu_x$ by
\[
 \mu_x(a):=
 \bigl|\{r\in\{1,\ldots,k\}:a_r=a\}\bigr|
 \qquad\text{for every }a\in A.
\]
Uniqueness of atomic decomposition up to order ensures that $\mu_x$ does not depend on the chosen decomposition. Because the atomic decomposition is finite and nonempty, $\mu_x\in\Z_+^{(A)}\setminus\{0\}$. For any $x,y\in X$, concatenating their atomic decompositions gives
\begin{equation}\label{eq:multiplicity}
 \mu_{x\circ y}=\mu_x+\mu_y.
\end{equation}
Let $A_x:=\{a\in A:\mu_x(a)>0\}$ be the finite set of atoms of $x$.  Since $X$ is closed under $\circ$, every nonzero vector in $\Z_+^{(A)}$ equals $\mu_x$ for some $x$.  We do not assume that concatenation is commutative. For example, $a\circ b$ and $b\circ a$ may be distinct alternatives even though they have the same multiplicity vector.

Let $\Z^{(A)}$ denote the set of functions $g:A\to\Z$ such that $\{a\in A:g(a)\ne0\}$ is finite. For any $g\in\Z^{(A)}$ and $t:A\to\R$, define $g\cdot t:=\sum_{a:g(a)\ne0}g(a)t(a)$. For any $g\in\Z^{(A)}$, there exist $x,y\in X$ such that $g=\mu_x-\mu_y$.

Let $\suc$ be a binary relation on $X$, and let $\succp$ and $\ind$ denote its asymmetric and symmetric parts, respectively. Following \citet[Section~2]{Nebel2024}, we say that $(X,\suc,\circ)$ is an \emph{extensive structure} if the following five conditions hold for any $x,y,z,w\in X$.
\begin{itemize}[topsep=4pt,itemsep=2pt]
\item \emph{Transitivity.} If $x\suc y$ and $y\suc z$, then $x\suc z$.
\item \emph{Completeness.} $x\suc y$ or $y\suc x$.
\item \emph{Weak Associativity.} $x\circ(y\circ z)\ind(x\circ y)\circ z$.
\item \emph{Monotonicity.} $x\suc y$ if and only if $x\circ z\suc y\circ z$, if and only if $z\circ x\suc z\circ y$.
\item \emph{Archimedean Axiom.} If $x\succp y$, then $mx\circ z\suc my\circ w$ for some positive integer $m$.
\end{itemize}
Since $\circ$ is associative, Weak Associativity follows from Completeness.

An \emph{ordering}, or \emph{weak ordering}, is a complete and transitive binary relation. For each $i\in N$, let $R_i$ denote individual $i$'s ordering on $X$, and let $P_i$ and $I_i$ denote its asymmetric and symmetric parts, respectively. By \citet[Theorem~3.1]{Krantz1971}, $(X,R_i,\circ)$ is an extensive structure if and only if there exists a function $U_i:X\to\R$ such that, for any $x,y\in X$,
\begin{equation}\label{eq:representation}
 xR_iy\ \Longleftrightarrow\ U_i(x)\geq U_i(y),
 \qquad
 U_i(x\circ y)=U_i(x)+U_i(y).
\end{equation}
We call $U_i$ an \emph{additive representation} of $R_i$. Any two additive representations of $R_i$ differ by a positive scale factor.

A \emph{preference profile} is a tuple $R=(R_i)_{i\in N}$. We define the \emph{Extensive Domain} $D$ as the set of all preference profiles for which $(X,R_i,\circ)$ is an extensive structure for every $i\in N$. For any $R\in D$, we call $U=(U_i)_{i\in N}$ a \emph{utility profile} representing $R$ if each $U_i$ is an additive representation of $R_i$. For any $x\in X$, we define the utility vector at $x$ by $U(x):=(U_i(x))_{i\in N}$. By additivity, for any $i\in N$ and $x\in X$,
\begin{equation}\label{eq:atomsum}
 U_i(x)=\sum_{a\in A_x}\mu_x(a)U_i(a).
\end{equation}
Conversely, by \citet[Lemma~1]{Nebel2024}, we can assign arbitrary utility vectors in $\R^N$ to the atoms and extend the assignment to a utility profile by \eqref{eq:atomsum}.

Let $\mathcal R$ denote the set of orderings on $X$.  An Arrovian social welfare function $f:D\to\mathcal R$ assigns a social ordering $\suc_R=f(R)$ to each profile.  As usual, $\succp_R$ and $\ind_R$ denote its asymmetric and symmetric parts.  For a utility profile $U$ representing $R$, we also write $\suc_U$ for $\suc_R$.

\subsection{Independence and social extensiveness}

For any $S\subseteq X$, let $S^\circ$ denote the set of all finite concatenations of alternatives in $S$.

\par\medskip\noindent\textbf{Ratio IIA.} For any $x,y\in X$ and $R,R'\in D$, if
\[
 R_i|_{\{x,y\}^\circ}=R'_i|_{\{x,y\}^\circ}
 \quad\text{for every }i\in N,
\]
then $x\suc_Ry$ if and only if $x\suc_{R'}y$.

\par\medskip\noindent \citet[Proposition~2]{Nebel2024} shows that, on the Extensive Domain, Ratio IIA is equivalent to the following condition.

\par\nobreak\noindent\textbf{Utility IIA.} For any $x,y\in X$, $R,R'\in D$, and additive utility profiles $U,U'$ representing $R,R'$, if $U(x)=U'(x)$ and $U(y)=U'(y)$, then $x\suc_Ry$ if and only if $x\suc_{R'}y$.

\par\medskip\noindent\textbf{Arrow's IIA.} For any $x,y\in X$ and $R,R'\in D$, if
\[
 R_i|_{\{x,y\}}=R'_i|_{\{x,y\}}
 \quad\text{for every }i\in N,
\]
then $x\suc_Ry$ if and only if $x\suc_{R'}y$.

\par\medskip\noindent\textbf{Extensive Social Preference.} For any $R\in D$, $(X,\suc_R,\circ)$ is an extensive structure.

If $f$ satisfies Extensive Social Preference, then for each $R\in D$, the social ordering $\suc_R$ admits an additive representation $V_R:X\to\mathbb R$, unique up to multiplication by a positive constant.

\subsection{Non-imposition, Pareto conditions, and dictatorship}

\par\nobreak\noindent\textbf{Weak non-imposition (NI).} For any $x,y\in X$, there exists $R\in D$ such that $x\suc_Ry$.

\par\medskip\noindent\textbf{Strict Non-imposition (Strict NI).} For any distinct $x,y\in X$, there exists $R\in D$ such that $x\succp_Ry$.

If there exist distinct $x,y\in X$ with $\mu_x=\mu_y$, Extensive Social Preference implies $x\ind_Ry$ for every $R\in D$, so Strict NI cannot be satisfied. We therefore introduce a version of strict non-imposition that is compatible with Extensive Social Preference.

\par\nobreak\noindent\textbf{Domain-relative Strict Non-imposition (Strict NI$_D$).} For any $x,y\in X$ with $\mu_x\ne\mu_y$, there exists $R\in D$ such that $x\succp_Ry$.

\par\medskip\noindent\textbf{Weak Pareto.} For any $x,y\in X$ and $R\in D$, if $xP_i y$ for every $i\in N$, then $x\succp_Ry$.  \emph{Inverse Weak Pareto} replaces the conclusion by $y\succp_Rx$.

\par\medskip\noindent We call a social welfare function $f$ a \emph{null rule} if society is indifferent between all alternatives at every profile. We call $f$ an \emph{imposed rule} if there exists an extensive ordering $\suc^0$ such that $f(R)=\suc^0$ for every $R\in D$.

\par\medskip\noindent An individual $d\in N$ is a \emph{dictator} of $f$ if, for any $x,y\in X$ and $R\in D$,
\[
 xP_dy\quad\Longrightarrow\quad x\succp_Ry.
\]

An individual $d\in N$ is a \emph{strong dictator} of $f$ if, for any $x,y\in X$ and $R\in D$,
\[
 x\suc_Ry\quad\Longleftrightarrow\quad xR_dy.
\]

An individual $d\in N$ is an \emph{inverse dictator} of $f$ if, for any $x,y\in X$ and $R\in D$,
\[
 xP_dy\quad\Longrightarrow\quad y\succp_Rx.
\]

An individual $d\in N$ is a \emph{strong inverse dictator} of $f$ if, for any $x,y\in X$ and $R\in D$,
\[
 x\suc_Ry\quad\Longleftrightarrow\quad yR_dx.
\]

For any social welfare function $f$, we call $f$ \emph{dictatorial} if it has a dictator, and \emph{strongly dictatorial} if it has a strong dictator. We call $f$ \emph{inversely dictatorial} if it has an inverse dictator, and \emph{strongly inversely dictatorial} if it has a strong inverse dictator. The distinction between dictatorship and strong dictatorship is the one used in the welfarist literature on ratio-scale measurable utilities \citep{TsuiWeymark1997,BossertWeymark2004}.

\section{The fixed-population classification}\label{sec:classification}

To prove Theorem~\ref{thm:main}, we consider a social welfare function $f$ satisfying Ratio IIA and Extensive Social Preference. If $f$ violates NI, society strictly prefers some $x$ to some $y$ at every profile. We show that $f$ is then an imposed rule. If $f$ satisfies NI, we show that $f$ is null, strongly dictatorial, or strongly inversely dictatorial.

\subsection{From Ratio IIA to Arrow's IIA}\label{sec:collapse}

We reproduce Lemma~1 and Theorem~1 of \citet{DoiOkamoto2026} and their proofs. Both results hold even when $n=1$.

\begin{lemma}[{\citealp[Lemma~1]{DoiOkamoto2026}}]\label{lem:freeatom}
Fix $x,y\in X$.  There is an atom $a=a(x,y)$ such that, for any utility profile $U$ and any $w\in\R^N$, there is a utility profile $W$ satisfying
\begin{equation}\label{eq:freeatom}
 W(x)=U(x),\qquad W(y)=U(y),\qquad W(a)=w.
\end{equation}
\end{lemma}

\begin{proof}
Take any three distinct atoms $a_1,a_2,a_3\in A$. Consider the equations
\[
 \sum_{j=1}^3\mu_x(a_j)s_j=0,
 \qquad
 \sum_{j=1}^3\mu_y(a_j)s_j=0.
\]
With two homogeneous linear equations in three unknowns, we can choose a solution $(s_1,s_2,s_3)\ne(0,0,0)$. Define $s^*:A\to\R$ by $s^*(a_j)=s_j$ for $j=1,2,3$ and $s^*(b)=0$ for all other atoms $b$. Choose an index $j$ with $s_j\ne0$ and set $a=a_j$. Then
\[
 \mu_x\cdot s^*=\mu_y\cdot s^*=0,
 \qquad s^*(a)\ne0.
\]
We choose $a$ and $s^*$ using only $x$ and $y$.

Take any utility profile $U$ and any $w\in\R^N$. For each $i\in N$, let $t_i=U_i|_A$ and define
\[
 \lambda_i=\frac{w_i-t_i(a)}{s^*(a)},
 \qquad
 t'_i=t_i+\lambda_i s^*.
\]
By the definition of $\lambda_i$, we have $t'_i(a)=w_i$. Since $\mu_x\cdot s^*=\mu_y\cdot s^*=0$, we have
\[
 \mu_x\cdot t'_i=\mu_x\cdot t_i=U_i(x),
 \qquad
 \mu_y\cdot t'_i=\mu_y\cdot t_i=U_i(y).
\]
By \citet[Lemma~1]{Nebel2024}, we can choose a utility profile $W$ such that $W_i|_A=t'_i$ for every $i\in N$. Thus $W$ satisfies \eqref{eq:freeatom}.
\end{proof}

\begin{proposition}[{\citealp[Theorem~1]{DoiOkamoto2026}}]\label{thm:collapse}
On the Extensive Domain, Ratio IIA and Monotonicity of the social ordering imply Arrow's IIA.
\end{proposition}
\begin{proof}
Suppose that $f$ satisfies Ratio IIA on the Extensive Domain and that $f(R)$ satisfies Monotonicity for every $R\in D$. Take any $x,y\in X$ and any $R,R'\in D$ such that $R_i\rvert_{\{x,y\}}=R'_i\rvert_{\{x,y\}}$ for every $i\in N$. We show that $x\suc_R y$ if and only if $x\suc_{R'} y$.

Since $f$ satisfies Ratio IIA, we can use Utility IIA by \citet[Proposition~2]{Nebel2024}. Choose utility profiles $U,U'$ representing $R,R'$, respectively. For each $i\in N$ with $U_i(x)\ne U_i(y)$, multiply $U'_i$ by a positive constant so that $U_i(x)-U_i(y)=U'_i(x)-U'_i(y)$. If $i$ is indifferent between $x$ and $y$, both differences are already zero. Let
\begin{equation}\label{eq:delta}
 \delta:=U(x)-U'(x)=U(y)-U'(y).
\end{equation}

Let $a=a(x,y)$ be given by Lemma \ref{lem:freeatom}.  Construct utility profiles $W,W'$ satisfying
\begin{equation}\label{eq:WWprime}
\begin{array}{lll}
 W(x)=U(x),&W(y)=U(y),&W(a)=0,\\
 W'(x)=U'(x),&W'(y)=U'(y),&W'(a)=\delta.
\end{array}
\end{equation}
By Utility IIA, $x\suc_Ry$ if and only if $x\suc_Wy$, and $x\suc_{R'}y$ if and only if $x\suc_{W'}y$.  By Monotonicity, $x\suc_Wy$ if and only if $x\circ a\suc_Wy\circ a$, and likewise for $W'$.  By \eqref{eq:delta} and additivity,
\begin{align*}
    &W(x\circ a)=U(x)=U'(x)+\delta=W'(x\circ a), \text{ and} \\
    &W(y\circ a)=U(y)=U'(y)+\delta=W'(y\circ a).
\end{align*}
Therefore, by Utility IIA, $x\circ a\suc_Wy\circ a$ if and only if $x\circ a\suc_{W'}y\circ a$. Combining these equivalences, we conclude that $x\suc_R y$ if and only if $x\suc_{R'}y$.
\end{proof}

\begin{remark}
Without Monotonicity, a rule can satisfy Ratio IIA and violate Arrow's IIA. In Example~1, \citet{Nebel2024} constructs a rule for two individuals based on the Nash-type social welfare orderings of \citet{NaumovaYanovskaya2001}. When both individuals have positive utilities at both alternatives, society ranks the alternatives by the product of the two individuals' utilities. Take any two distinct atoms $a,b$ and choose utility profiles $U,U'$ with
\[
\begin{array}{c@{\qquad}cc}
   & a & b\\
 U & (3,1) & (1,2)\\
 U'& (2,1) & (1,3)
\end{array}
\]
At both profiles, individual~1 strictly prefers $a$ to $b$ and individual~2 strictly prefers $b$ to $a$. At $U$, society strictly prefers $a$ to $b$ since $ 3\cdot 1>1\cdot 2$. At $U'$, society strictly prefers $b$ to $a$ since $ 1\cdot 3>2\cdot 1$.
\end{remark}

\subsection{All-or-nothing imposition}\label{sec:imposition}

We first establish two lemmas about individual and social rankings of three alternatives. For any $T\subseteq X$ with $|T|=3$, $T$ is \emph{free} if, for any collection $(Q_i)_{i\in N}$ of weak orderings on $T$, there exists a profile $R=(R_i)_{i\in N}\in D$ such that
\[
 xR_i y \quad\Longleftrightarrow\quad xQ_i y
 \qquad\text{for every }i\in N\text{ and any }x,y\in T.
\]

\begin{lemma}\label{lem:freetriple}
For any $p,q,r\in X$, if $\mu_p-\mu_q$ and $\mu_q-\mu_r$ are linearly independent, then $\{p,q,r\}$ is free.
\end{lemma}

\begin{proof}
Take any $p,q,r\in X$ such that $g:=\mu_p-\mu_q$ and $h:=\mu_q-\mu_r$ are linearly independent over $\R$. Since $g$ and $h$ are linearly independent, $p,q,r$ are distinct. Let $T=\{p,q,r\}$ and take any profile $(Q_i)_{i\in N}$ of weak orderings on $T$. We show that we can choose a profile $R=(R_i)_{i\in N}\in D$ such that, for every $i\in N$ and any $x,y\in T$, $xR_i y$ if and only if $xQ_i y$.

Since $T$ is finite, for each $i\in N$ we can choose a function $u_i:T\to\R$ that represents $Q_i$. For each $i\in N$, let
\[
 \alpha_i=u_i(p)-u_i(q),\qquad \beta_i=u_i(q)-u_i(r).
\]
We construct atom utilities $t_i:A\to\R$ satisfying $g\cdot t_i=\alpha_i$ and $h\cdot t_i=\beta_i$ for every $i\in N$.

Since $g$ and $h$ are linearly independent, $g\ne 0$. Choose an atom $a\in A$ with $g(a)\ne 0$ and let $\lambda=h(a)/g(a)$. Since $h(a)=\lambda g(a)$ and $h$ is not a scalar multiple of $g$, we can choose an atom $b\in A\setminus\{a\}$ with $h(b)\ne\lambda g(b)$.

For each $i\in N$, let $t_i:A\to\R$ be given by
\[
 t_i(b)=\frac{\beta_i-\lambda\alpha_i}{h(b)-\lambda g(b)},
 \qquad
 t_i(a)=\frac{\alpha_i-g(b)t_i(b)}{g(a)},
\]
and $t_i(c)=0$ for every $c\in A\setminus\{a,b\}$. By the definition of $t_i(a)$, for every $i\in N$ we have
\[
 g\cdot t_i=g(a)t_i(a)+g(b)t_i(b)=\alpha_i.
\]
Since $h(a)=\lambda g(a)$, for every $i\in N$ we also have
\[
 \begin{aligned}
 h\cdot t_i-\lambda(g\cdot t_i)
 &=\bigl(h(a)-\lambda g(a)\bigr)t_i(a)
   +\bigl(h(b)-\lambda g(b)\bigr)t_i(b)\\
 &=\bigl(h(b)-\lambda g(b)\bigr)t_i(b)
  =\beta_i-\lambda\alpha_i.
 \end{aligned}
\]
Substituting $g\cdot t_i=\alpha_i$ gives $h\cdot t_i=\beta_i$.

By Lemma~1 of \citet{Nebel2024}, we can choose a utility profile $U=(U_i)_{i\in N}$ such that $U_i(c)=t_i(c)$ for every $i\in N$ and every atom $c\in A$. Let $R=(R_i)_{i\in N}\in D$ be the profile represented by $U$. Then, for every $i\in N$ and any $x\in X$ we have $U_i(x)=\mu_x\cdot t_i$. Hence, for every $i\in N$,
\[
 \begin{aligned}
 U_i(p)-U_i(q)
   &=(\mu_p-\mu_q)\cdot t_i=g\cdot t_i
     =\alpha_i=u_i(p)-u_i(q),\\
 U_i(q)-U_i(r)
   &=(\mu_q-\mu_r)\cdot t_i=h\cdot t_i
     =\beta_i=u_i(q)-u_i(r).
 \end{aligned}
\]
Therefore, for every $i\in N$ and any $x,y\in T$, we have
\[
 xR_i y
 \quad\Longleftrightarrow\quad U_i(x)\geq U_i(y)
 \quad\Longleftrightarrow\quad u_i(x)\geq u_i(y)
 \quad\Longleftrightarrow\quad xQ_i y.
\]
Thus $T$ is free.
\end{proof}

In the next lemma, we follow \citet{MosselTamuz2012} in constructing the relation $C(f)$ on a free triple. They attribute the argument to \citet{Wilson1972}.

\begin{lemma}\label{lem:cleric}
Take any free triple $T\subseteq X$ and suppose the restriction of $f$ to $T$ satisfies Arrow's IIA. Let $\suc^C$ be the relation on $T$ given, for any $a,b\in T$, by
\begin{equation}\label{eq:cleric}
 a\suc^C b
 \quad\Longleftrightarrow\quad
 a\suc_R b \text{ for some } R\in D.
\end{equation}
Then $\suc^C$ is a weak ordering. Moreover, the following statements hold.
\begin{enumerate}[label=(\roman*)]
 \item For any $a,b\in T$, $a\succ^C b$ if and only if $a\succp_R b$ for every $R\in D$.
\item For any $a,b,c\in T$, if $a\succp_R b$ for every $R\in D$ and there exist $P,Q\in D$ such that $b\suc_P c$ and $c\suc_Q b$, then $a\succp_R c$ for every $R\in D$.
\end{enumerate}
\end{lemma}

\begin{proof}
We first show that $\suc^C$ is a weak ordering. Take any profile $R^0\in D$ and any $a,b\in T$. By completeness of $f(R^0)$, we have $a\suc_{R^0}b$ or $b\suc_{R^0}a$. Hence, by \eqref{eq:cleric}, $a\suc^C b$ or $b\suc^C a$. Thus $\suc^C$ is complete.

To prove transitivity, take any $a,b,c\in T$ such that $a\suc^C b$ and $b\suc^C c$. We show that $a\suc^C c$. If $a=c$, then $a\suc^C c$ by reflexivity. If $a=b$, we have $a\suc^C c$ because $b\suc^C c$. If $b=c$, we have $a\suc^C c$ because $a\suc^C b$. Now suppose that $a,b,c$ are distinct. By \eqref{eq:cleric}, we can choose profiles $R^1,R^2\in D$ such that $a\suc_{R^1}b$ and $b\suc_{R^2}c$. Let $U$ and $V$ be utility profiles representing $R^1$ and $R^2$, respectively. For each $i\in N$, let $w_i:T\to\R$ be given by
\[
 w_i(a)=U_i(a)-U_i(b),\qquad
 w_i(b)=0,\qquad
 w_i(c)=V_i(c)-V_i(b),
\]
and let $H_i$ be the weak ordering on $T$ represented by $w_i$. Since $T$ is free, we can choose a profile $R^*\in D$ such that $R_i^*\rvert_T=H_i$ for every $i\in N$. By the definition of $w_i$, for every $i\in N$ we have
\[
 R_i^*\rvert_{\{a,b\}}=R_i^1\rvert_{\{a,b\}},
 \qquad
 R_i^*\rvert_{\{b,c\}}=R_i^2\rvert_{\{b,c\}}.
\]
By Arrow's IIA, we have $a\suc_{R^*}b$ because each individual ranks $a$ and $b$ as at $R^1$. Similarly, we have $b\suc_{R^*}c$ because each individual ranks $b$ and $c$ as at $R^2$. By transitivity of $f(R^*)$, we have $a\suc_{R^*}c$. Hence $a\suc^C c$ by \eqref{eq:cleric}. We have thus shown that $\suc^C$ is a weak ordering.

For (i), take any $a,b\in T$.

$(\Longrightarrow)$ Suppose $a\succ^C b$. Take any $R\in D$. We show that $a\succp_R b$. Since $b\not\suc^C a$, \eqref{eq:cleric} gives $b\not\suc_R a$. By completeness of $f(R)$, we have $a\suc_R b$, and hence $a\succp_R b$.

$(\Longleftarrow)$ Suppose $a\succp_R b$ for every $R\in D$. We show that $a\succ^C b$. Take any $R'\in D$. Since $a\succp_{R'} b$, we have $a\suc^C b$ by \eqref{eq:cleric}. Moreover, since $b\not\suc_R a$ for every $R\in D$, we have $b\not\suc^C a$. Thus $a\succ^C b$.

For (ii), take any $a,b,c\in T$ such that $a\succp_R b$ for every $R\in D$ and there exist $P,Q\in D$ with $b\suc_P c$ and $c\suc_Q b$. We show that $a\succp_R c$ for every $R\in D$. By (i), $a\succ^C b$, and by \eqref{eq:cleric}, $b\suc^C c$. By transitivity, $a\suc^C b$ and $b\suc^C c$ give $a\suc^C c$. If $c\suc^C a$, then $b\suc^C c$ and transitivity would give $b\suc^C a$, contrary to $a\succ^C b$. Hence $a\succ^C c$. By (i), $a\succp_R c$ for every $R\in D$.
\end{proof}

We can now state the central structural result.

\begin{theorem}\label{thm:allornothing}
Suppose $f$ satisfies Ratio IIA and Extensive Social Preference on the Extensive Domain.  If there are $x,y\in X$ such that
\begin{equation}\label{eq:fixedpair}
 x\succp_Ry\qquad\text{for every }R\in D,
\end{equation}
then $f$ is imposed.
\end{theorem}

\begin{proof}
By Proposition~\ref{thm:collapse}, $f$ satisfies Arrow's IIA. For each $R\in D$, we can choose an additive representation $V_R$ of $f(R)$ by Extensive Social Preference. By additivity, for any $R\in D$ and $x,y\in X$, we have
\begin{equation}\label{eq:socialhom}
 V_R(x)-V_R(y)=(\mu_x-\mu_y)\cdot(V_R\rvert_A).
\end{equation}

Suppose that there exist $x_0,y_0\in X$ such that $x_0\succp_R y_0$ for every $R\in D$. We show that $f(P)=f(Q)$ for any $P,Q\in D$. Suppose, for a contradiction, that $f(P)\ne f(Q)$ for some $P,Q\in D$. Interchanging $P$ and $Q$ if necessary, we can choose $x,y\in X$ such that $y\suc_Q x$ but $y\not\suc_P x$. By completeness, $x\succp_P y$.

Let $g=\mu_{x_0}-\mu_{y_0}$ and $h=\mu_x-\mu_y$. If $h=\lambda g$ for some $\lambda\in\R$, then by \eqref{eq:socialhom} we have
\[
 V_R(x)-V_R(y)=\lambda\bigl(V_R(x_0)-V_R(y_0)\bigr)
 \qquad\text{for every }R\in D.
\]
At $P$, we have $V_P(x)>V_P(y)$ and $V_P(x_0)>V_P(y_0)$, so $\lambda>0$. At $Q$, we have $V_Q(x)\leq V_Q(y)$ and $V_Q(x_0)>V_Q(y_0)$, so $\lambda\leq0$. Thus no real number $\lambda$ satisfies $h=\lambda g$. We also have $g\ne0$ because $g\cdot(V_P\rvert_A)=V_P(x_0)-V_P(y_0)>0$.

Since $x\succp_P y$, we can use the Archimedean Axiom at $P$ to choose a positive integer $m$ with $mx\circ y_0\suc_P my\circ x_0$. Let
\[
 p=my\circ x_0,\qquad q=my\circ y_0,\qquad r=mx\circ y_0.
\]
By \eqref{eq:multiplicity}, $\mu_p-\mu_q=g$ and $\mu_q-\mu_r=-mh$. We cannot have $-mh=\lambda g$ for any $\lambda\in\R$, since we would then have $h=-(\lambda/m)g$. Since $g\ne0$ and $-mh$ is not a multiple of $g$, we conclude from Lemma~\ref{lem:freetriple} that $\{p,q,r\}$ is free.

By additivity, for any $R\in D$, we have
\[
 V_R(p)-V_R(q)=V_R(x_0)-V_R(y_0)>0,\qquad
 V_R(r)-V_R(q)=m\bigl(V_R(x)-V_R(y)\bigr).
\]
Thus $p\succp_R q$ for every $R\in D$. Since $y\suc_Q x$ and $x\succp_P y$, we have $q\suc_Q r$ and $r\suc_P q$ by the second equality. Applying Lemma~\ref{lem:cleric}(ii) to $p,q,r$, we conclude that $p\succp_P r$. By our choice of $m$, we have $mx\circ y_0\suc_P my\circ x_0$. Since $r=mx\circ y_0$ and $p=my\circ x_0$, we have $r\suc_P p$, which contradicts $p\succp_P r$.

Thus $f(P)=f(Q)$ for any $P,Q\in D$. Fix any $R^0\in D$ and let $\suc^0=f(R^0)$. By Extensive Social Preference at $R^0$, $(X,\suc^0,\circ)$ is an extensive structure. Since $f(R)=\suc^0$ for every $R\in D$, $f$ is an imposed rule.
\end{proof}

\subsection{From dictatorship to strong dictatorship}\label{sec:strong}

We now ask whether society can strictly prefer $x$ to $y$ when a dictator or an inverse dictator is indifferent between $x$ and $y$.\footnote{Part~(i) of Theorem~\ref{thm:strong} also appears as Proposition~1 in our companion paper \citep{DoiOkamoto2026}.}

\begin{theorem}\label{thm:strong}
Under Extensive Domain, Ratio IIA, and Extensive Social Preference:
\begin{enumerate}[label=(\roman*)]
 \item every dictatorship is strongly dictatorial;
 \item every inverse dictatorship is strongly inversely dictatorial.
\end{enumerate}
\end{theorem}

\begin{proof}
For (i), suppose that $f$ is dictatorial and let $d\in N$ be a dictator of $f$. Since society follows the strict preferences of $d$, we need only show that society is indifferent between any two alternatives whenever $d$ is. Take any $R\in D$ and any $x,y\in X$ with $xI_d y$.

Let $U$ be a utility profile representing $R$. By Lemma~\ref{lem:freeatom}, we can choose an atom $a\in A$ and a utility profile $W$ such that $W(x)=U(x)$, $W(y)=U(y)$, and $W_i(a)=1$ for every $i\in N$. Let $R'\in D$ be the profile represented by $W$. On the Extensive Domain, $f$ satisfies Utility IIA because it satisfies Ratio IIA. Applying Utility IIA to $(x,y)$ and $(y,x)$, we have $f(R')\rvert_{\{x,y\}}=f(R)\rvert_{\{x,y\}}$. Since $W_d(x)=W_d(y)$ and $W_d(a)=1$, by additivity we have
\[
 W_d(my\circ 2a)-W_d(mx\circ a)=1
 \qquad\text{for every positive integer }m.
\]
Since $d$ is a dictator, $my\circ 2a\succp_{R'}mx\circ a$ for every positive integer $m$. If $x\succp_{R'}y$, we could apply the Archimedean Axiom for $f(R')$ to $x,y,a,2a$ and choose a positive integer $m$ such that $mx\circ a\suc_{R'}my\circ 2a$, a contradiction. Interchanging $x$ and $y$, we reach the same contradiction if $y\succp_{R'}x$. By completeness, $x\ind_{R'}y$. Since society ranks $x$ and $y$ in the same way at $R'$ and $R$, we have $x\ind_R y$. Thus $d$ is a strong dictator of $f$.

For (ii), suppose that $f$ is inversely dictatorial and let $d\in N$ be an inverse dictator of $f$. Repeat the construction in (i) with $W_i(a)=-1$ for every $i\in N$. We now have $W_d(my\circ 2a)-W_d(mx\circ a)=-1$. Since society reverses the strict preferences of $d$, we again have $my\circ 2a\succp_{R'}mx\circ a$ for every positive integer $m$. As in (i), we conclude that society is indifferent between $x$ and $y$ whenever $d$ is. Thus $d$ is a strong inverse dictator of $f$.
\end{proof}

\subsection{Classification and corollaries}
\label{sec:classification-corollaries}

To classify the rules that satisfy NI, we first extend Theorem~3 of \citet{Wilson1972} to the Extensive Domain.%
\footnote{For extensions of Wilson's theorem to private-goods economies, see \citet{Border1983}, \citet{BordesLeBreton1989}, and \citet{Campbell1989}. See also \citet{LeBretonWeymark2011}.} By Proposition~\ref{thm:collapse}, if $f$ satisfies Ratio IIA and Extensive Social Preference, then $f$ satisfies Arrow's IIA.

\citet[Theorem~1]{BordesHammondLeBreton2005} extend Wilson's theorem to social welfare functionals and require saturation of the utility domain. As \citet[footnote~4]{Nebel2024} observes, the Extensive Domain is a saturating preference domain in the sense of \citet{Kalai1979}, but the domain of additive utility profiles is not saturating. For example, an individual can strictly prefer $a$ to $a\circ a$ or $a\circ a$ to $a$. However, we cannot assign utilities to $a$ and $a\circ a$ independently, since $U_i(a\circ a)=2U_i(a)$. Hence we cannot directly apply Theorem~1 of \citet{BordesHammondLeBreton2005}.

In the proof of Proposition~\ref{prop:wilson}, we apply Theorem~3 of \citet{Wilson1972} to the social welfare function induced on each free triple.

\begin{proposition}\label{prop:wilson}
On the Extensive Domain, every social welfare function satisfying Arrow's IIA and NI is null, dictatorial, or inversely dictatorial.
\end{proposition}

\begin{proof}
Suppose $f$ satisfies Arrow's IIA and NI. Take any free triple $T\subseteq X$ and any profile $Q=(Q_i)_{i\in N}$ of weak orderings on $T$. Since $T$ is free, we can choose a profile $R\in D$ such that $R_i\rvert_T=Q_i$ for every $i\in N$. Let $f_T(Q)$ be the restriction of $f(R)$ to $T$. By Arrow's IIA, for any $x,y\in T$, society ranks $x$ and $y$ in the same way at all profiles where each individual ranks $x$ and $y$ as in $Q$. Hence $f_T$ is well defined and satisfies Arrow's IIA. For any $x,y\in T$, we can choose $R\in D$ with $x\suc_R y$ by NI. Restricting this profile to $T$, we see that $f_T$ also satisfies NI. Since we have defined $f_T$ on all profiles of weak orderings on $T$, we conclude from \citet[Theorem~3]{Wilson1972} that $f_T$ is null, dictatorial, or inversely dictatorial.

Take any two free triples $T_1,T_2\subseteq X$ with at least two alternatives in common. Fix any distinct $x,y\in T_1\cap T_2$. For any $R'\in D$, we can use $R'$ itself to extend its restriction to either triple. Thus $f_{T_1}$ and $f_{T_2}$ both rank $x$ and $y$ as in $f(R')$. In particular, consider a profile at which everyone strictly prefers $x$ to $y$. Society is indifferent between $x$ and $y$ if the rule is null, strictly prefers $x$ to $y$ if it is dictatorial, and strictly prefers $y$ to $x$ if it is inversely dictatorial. Hence both rules are null, both are dictatorial, or both are inversely dictatorial.

Suppose $f_{T_1}$ and $f_{T_2}$ have distinct dictators $d_1$ and $d_2$, respectively. Since $T_1$ is free, choose a profile $R''\in D$ at which $d_1$ strictly prefers $x$ to $y$ and every other individual strictly prefers $y$ to $x$. Since $d_1$ is a dictator of $f_{T_1}$, we must have $x\succp_{R''}y$. Since $d_2$ is a dictator of $f_{T_2}$, we must also have $y\succp_{R''}x$, a contradiction. If $d_1$ and $d_2$ were distinct inverse dictators, we would have $y\succp_{R''}x$ and $x\succp_{R''}y$, respectively, again a contradiction.

Fix a set $B\subseteq A$ of three distinct atoms. Since their multiplicity vectors are distinct coordinate unit vectors, they are linearly independent, and $B$ is free by Lemma~\ref{lem:freetriple}.

Take any $p,q\in X$ with $\mu_p\ne\mu_q$. Since the three multiplicity vectors of the atoms in $B$ are linearly independent, we can choose $a\in B$ such that $\mu_a$ is not a linear combination of $\mu_p$ and $\mu_q$. Then $\mu_a-\mu_p$ cannot be a multiple of $\mu_p-\mu_q$. Since $\mu_p-\mu_q\ne 0$, these two differences are linearly independent. Hence $\{a,p,q\}$ is free by Lemma~\ref{lem:freetriple}. Applying the same argument to $p$ and $a$, choose $b\in B$ such that $\{b,p,a\}$ is free. The triples $B$ and $\{b,p,a\}$ share $\{a,b\}$, and $\{b,p,a\}$ and $\{a,p,q\}$ share $\{a,p\}$. We apply the argument for triples with two alternatives in common first to $B$ and $\{b,p,a\}$ and then to $\{b,p,a\}$ and $\{a,p,q\}$. If $f_B$ is null, so is $f_{\{a,p,q\}}$. Likewise, any dictator of $f_B$ is a dictator of $f_{\{a,p,q\}}$, and any inverse dictator of $f_B$ is an inverse dictator of $f_{\{a,p,q\}}$.

Now take any $p,q\in X$ with $\mu_p=\mu_q$. By \eqref{eq:atomsum}, every individual is indifferent between $p$ and $q$ at every profile. By Arrow's IIA, society ranks $p$ and $q$ in the same way at every profile. Applying NI to $(p,q)$ and $(q,p)$, we therefore have $p\ind_{R'}q$ for every $R'\in D$.

Hence $f$ is null if $f_B$ is null. Any dictator of $f_B$ is a dictator of $f$, and any inverse dictator of $f_B$ is an inverse dictator of $f$. Since $B$ is free, the argument for $f_T$ shows that $f_B$ is null, dictatorial, or inversely dictatorial. We conclude that $f$ is null, dictatorial, or inversely dictatorial.
\end{proof}
In Proposition~\ref{prop:wilson}, we leave open how society ranks two alternatives when a dictator or an inverse dictator is indifferent between them. Suppose that $f$ satisfies Ratio IIA and Extensive Social Preference. By Theorem~\ref{thm:strong}, if $d$ is a dictator or an inverse dictator of $f$, then $xI_dy$ implies $x\ind_R y$ for any $x,y\in X$ and any $R\in D$.

In Theorem~\ref{thm:main}, we give a complete classification without requiring NI.

\begin{theorem}\label{thm:main}
On the Extensive Domain, a social welfare function satisfies Ratio IIA and Extensive Social Preference if and only if it belongs to one of the following classes:
\begin{enumerate}[label=(\roman*)]
 \item imposed rules;
 \item strong dictatorships;
 \item strong inverse dictatorships.
\end{enumerate}
\end{theorem}

\begin{proof}
Suppose $f$ satisfies Ratio IIA and Extensive Social Preference. By Proposition~\ref{thm:collapse}, $f$ satisfies Arrow's IIA.

First, suppose that $f$ satisfies NI. By Proposition~\ref{prop:wilson}, $f$ is null, dictatorial, or inversely dictatorial. The null rule is an imposed rule. By Theorem~\ref{thm:strong}, if $f$ is dictatorial, then it is strongly dictatorial, and if $f$ is inversely dictatorial, then it is strongly inversely dictatorial.

Next, suppose that $f$ violates NI. For some $x,y\in X$, society never ranks $x$ at least as high as $y$. By completeness, $y\succp_R x$ at every profile. By Theorem~\ref{thm:allornothing}, $f$ is an imposed rule.

Conversely, an imposed rule satisfies Ratio IIA and Extensive Social Preference because society uses a fixed extensive ordering. For a strong dictatorship with dictator $d$, we can represent social preferences by $U_d$. For a strong inverse dictatorship with inverse dictator $d$, we can use $-U_d$. Society needs only to know how $d$ ranks $x$ and $y$ to follow or reverse that ranking. Hence $f$ satisfies Ratio IIA. Since $U_d$ and $-U_d$ are additive, $f$ also satisfies Extensive Social Preference.
\end{proof}

Among imposed rules, only the null rule satisfies NI. To see why, apply NI to $(x,y)$ and $(y,x)$. Since society uses a fixed ordering, it must be indifferent between $x$ and $y$. With Strict NI$_D$, society must be able to rank any two distinct atoms strictly in either direction. Thus no imposed rule satisfies Strict NI$_D$.

\begin{corollary}[Wilson-type trichotomy and Murakami-type dichotomy]\label{cor:wilson}
Let $f$ be a social welfare function on the Extensive Domain. If $f$ satisfies NI, then $f$ satisfies Ratio IIA and Extensive Social Preference if and only if $f$ is null, strongly dictatorial, or strongly inversely dictatorial. If $f$ satisfies Strict NI$_D$, then $f$ satisfies Ratio IIA and Extensive Social Preference if and only if $f$ is strongly dictatorial or strongly inversely dictatorial.
\end{corollary}

Finally, we consider Weak Pareto. Take any two distinct atoms $a,b$. We can choose profiles $P,Q\in D$ such that everyone strictly prefers $a$ to $b$ at $P$ and $b$ to $a$ at $Q$. By Weak Pareto, we must have $a\succp_P b$ and $b\succp_Q a$. Neither an imposed rule nor a strong inverse dictatorship satisfies Weak Pareto. We therefore recover Theorem~3 of \citet{Nebel2024}.

\begin{corollary}[Nebel's Theorem 3]\label{cor:nebel}
On the Extensive Domain, a social welfare function satisfies Ratio IIA, Weak Pareto, and Extensive Social Preference if and only if it is strongly dictatorial.
\end{corollary}

\section{Roles and sharpness of the axioms}\label{sec:sharpness}

\subsection{Monotonicity}
In the proof of Proposition~\ref{thm:collapse}, we use Monotonicity to show that any social welfare function satisfying Ratio IIA also satisfies Arrow's IIA.\footnote{For a related result in a cardinal framework, see \citet{KalaiSchmeidler1977}, who proved dictatorship using their cardinal independence axiom, continuity, and Pareto.} We use neither the Archimedean Axiom nor an additive representation of social preferences. Without Monotonicity, a social welfare function can satisfy Ratio IIA and violate Arrow's IIA (Remark~1).

\subsection{The Archimedean Axiom}

We now keep Ratio IIA and Monotonicity but drop the Archimedean Axiom for social preferences.

\begin{example}\label{ex:lex}
Fix an individual $d\in N$ and three distinct atoms $a,b,c$. Society strictly prefers the alternative containing more copies of $a$. If $x$ and $y$ contain the same number of copies of $a$, society follows individual $d$'s ranking of $x$ and $y$. For any $g\in\Z^{(A)}$, define $\kappa(g):=g(a)$. Thus, for any $x,y\in X$,
\[
 \kappa(\mu_x-\mu_y)=\mu_x(a)-\mu_y(a).
\]
For each $R\in D$, choose an additive utility representation $U_d$ of $R_d$ and let $u_{d,R}(g)=g\cdot(U_d\rvert_A)$. Define the social ordering by
\begin{equation}\label{eq:lex}
 x\suc_R y
 \quad\Longleftrightarrow\quad
 \bigl(\kappa(g),u_{d,R}(g)\bigr)
 \succeq_{\mathrm{lex}}(0,0),
 \qquad g=\mu_x-\mu_y.
\end{equation}
Here $(s,t)\succeq_{\mathrm{lex}}(0,0)$ means that either $s>0$ or both $s=0$ and $t\ge0$. For any additive utility function $U_d$ representing $R_d$ and any $x,y\in X$, we have
\[
 u_{d,R}(\mu_x-\mu_y)=U_d(x)-U_d(y)\geq 0
 \quad\Longleftrightarrow\quad xR_dy.
\]
Since $\kappa(\mu_x-\mu_y)$ depends only on $x$ and $y$, $\suc_R$ does not depend on the choice of $U_d$. At every profile, the social ordering $\suc_R$ is complete and transitive and satisfies Monotonicity.

To verify Arrow's IIA, consider any $x,y\in X$. If $\kappa(\mu_x-\mu_y)\ne0$, society strictly prefers the alternative with more copies of $a$ at every profile. If $\kappa(\mu_x-\mu_y)=0$, then
\[
 x\suc_Ry\quad\Longleftrightarrow\quad xR_dy.
\]
Thus, if each individual ranks $x$ and $y$ in the same way at two profiles, so does society. The rule satisfies Arrow's IIA and hence Ratio IIA. For the atoms $a$ and $b$, we have
\[
 \kappa(\mu_a-\mu_b)=1
 \quad\Longrightarrow\quad
 a\succ_Rb\quad\text{for every }R,
\]
whereas $\kappa(\mu_b-\mu_c)=0$, so society ranks $b$ and $c$ as $d$ does. Since $d$ can reverse the ranking of $b$ and $c$ across profiles, the rule is not imposed. Nor is it dictatorial, since society strictly prefers $a$ to $b$ even when everyone strictly prefers $b$ to $a$. Group the alternatives by the number of copies of $a$. As in the analysis of \citet{Wilson1972}, society ranks the groups in the same order at every profile and follows $d$ within each group.

To see why the social ordering violates the Archimedean Axiom, choose a profile $R$ with $u_{d,R}(\mu_b-\mu_c)>0$ and put $g=\mu_a-\mu_b$ and $h=\mu_b-\mu_c$. In the lexicographic order, the value pairs for $g$ and $h$ are both strictly positive. For every positive integer $m$,
\[
 \bigl(\kappa(g-mh),u_{d,R}(g-mh)\bigr)
 =\bigl(1,u_{d,R}(g)-m u_{d,R}(h)\bigr)
 \succ_{\mathrm{lex}}(0,0).
\]
Thus $b\succp_R c$. Since the difference between the multiplicity vectors of $mc\circ a$ and $mb\circ b$ is $g-mh$, we have $mc\circ a\succp_R mb\circ b$ for every positive integer $m$. The Archimedean Axiom would require $mb\circ b\suc_R mc\circ a$ for some positive integer $m$.
\end{example}

We therefore cannot drop the Archimedean Axiom from Theorem~\ref{thm:allornothing}. We also need it in Theorem~\ref{thm:strong}. To see why, reverse the order of the two coordinates in Example~\ref{ex:lex} and define the social ordering by
\[
 x\suc_R y
 \quad\Longleftrightarrow\quad
 \bigl(u_{d,R}(g),\kappa(g)\bigr)
 \succeq_{\mathrm{lex}}(0,0),
 \qquad g=\mu_x-\mu_y.
\]
At every profile, the social ordering is complete and transitive and satisfies Monotonicity. The rule satisfies Arrow's IIA and hence Ratio IIA. For any $R\in D$ and any $x,y\in X$, if $xP_dy$, then $x\succp_R y$. Hence $d$ is a dictator. If $xI_dy$, then
\[
 x\suc_R y\quad\Longleftrightarrow\quad
 \mu_x(a)\geq\mu_y(a).
\]

Consider a profile $R$ with $U_d(a)=U_d(c)=0$ and $U_d(b)=1$. Since $U_d(a)=U_d(c)$, we have $aI_dc$. However, since $\mu_a(a)=1$ and $\mu_c(a)=0$, we have $a\succp_R c$. Hence $d$ is not a strong dictator. Moreover, $mc\circ b\succp_R ma\circ c$ for every $m\ge1$, in violation of the Archimedean Axiom.

\subsection{The number of atoms}

In Lemma~\ref{lem:freeatom}, we vary the utilities of three atoms while keeping the utilities of $x$ and $y$ fixed. For each individual, we have two homogeneous linear equations in the three changes in utility. We can therefore change the utility of at least one atom, even if all three atoms occur in $x$ or $y$.

If $a$ and $b$ are the only atoms, take $x=a$ and $y=b$. We cannot change either atom's utility while keeping the utilities of $x$ and $y$ fixed. With only two atoms, even the classification in Theorem~\ref{thm:main} can fail.

\begin{example}\label{ex:two-atoms}
Suppose there is one individual and $a$ and $b$ are the only atoms. For any $R\in D$, let
\[
 (V_R(a),V_R(b))=
 \begin{cases}
  (2,1) & \text{if } aR_1b,\\
  (1,2) & \text{if } bP_1a.
 \end{cases}
\]
Extend $V_R$ additively to $X$ and define $f$ by
\[
 x\suc_R y \quad\Longleftrightarrow\quad V_R(x)\ge V_R(y).
\]
By additivity of $V_R$, $f$ satisfies Extensive Social Preference. Since $V_R(a)>0$, we have $a\circ a\succp_R a$ for every $R\in D$. If $aR_1b$, then $a\succp_R b$. If $bP_1a$, then $b\succp_R a$.

To verify Ratio IIA, fix any $x,y\in X$. First suppose $\mu_x=t\mu_y$ for some $t>0$. Since $V_R(a),V_R(b)>0$, we have $V_R(y)>0$. By additivity, $V_R(x)=tV_R(y)$. Hence, for any $R\in D$,
\[
 x\suc_R y \quad\Longleftrightarrow\quad t\ge1.
\]
Now suppose there is no $t>0$ with $\mu_x=t\mu_y$. As $\mu_x$ and $\mu_y$ are nonzero and nonnegative, $\mu_x=t\mu_y$ is also impossible for $t\le0$. Since $\mu_x$ and $\mu_y$ are not proportional and have integer entries, there exist $s,t\in\mathbb{Q}$ such that
\[
 \mu_a-\mu_b=s\mu_x+t\mu_y.
\]
Clearing denominators, we obtain $k(\mu_a-\mu_b)=n_x\mu_x+n_y\mu_y$ for some positive integer $k$ and integers $n_x,n_y$.

We construct $p,q\in\{x,y\}^\circ$ with $\mu_p-\mu_q=k(\mu_a-\mu_b)$. For $z\in\{x,y\}$, include $n_z$ copies of $z$ in $p$ if $n_z>0$ and $-n_z$ copies in $q$ if $n_z<0$. Add one copy of $x$ to each so that $p$ and $q$ each contain at least one atom. By additivity and $k>0$, $pR_1q$ if and only if $aR_1b$. If $R_1$ and $R'_1$ agree on $\{x,y\}^\circ$, then $pR_1q$ if and only if $pR'_1q$, so $aR_1b$ if and only if $aR'_1b$. By construction, $V_R(a)=V_{R'}(a)$ and $V_R(b)=V_{R'}(b)$. Hence $x\suc_R y$ if and only if $x\suc_{R'}y$.
\end{example}

\section{Variable population and interpersonal comparisons}
\label{sec:population}

We now turn to the variable-population model of \citet[Section~4]{Nebel2024}. Let $\mathcal N=\{1,2,\ldots\}$ be the set of potential individuals and $N(x)$ the finite, nonempty set of individuals who exist in alternative $x$. For each $i\in\mathcal N$, there are at least three atoms in which only $i$ exists.

A \emph{life} is a pair $(x,i)$ with $i\in N(x)$. A profile $R$ is a single ordering of lives, so we can compare $(x,i)$ with $(y,j)$ even when $i\ne j$. On the \emph{Interpersonal Extensive Domain} $D$ defined in Section~\ref{app:pop-model} of the Appendix, we can represent $R$ by an additive utility function $U(x,i)$, unique up to multiplication by a positive constant common to all individuals. A generalized social welfare function $f$ assigns a social ordering $\suc_R=f(R)$ on $X$ to each $R\in D$.

\citet[Proposition~5]{Nebel2024} shows that Interpersonal Ratio IIA is equivalent to \emph{Generalized Utility IIA}. For any $x,y\in X$ and $R,R'\in D$ with additive representations $U,U'$, respectively, if $U(x,i)=U'(x,i)$ for every $i\in N(x)$ and $U(y,j)=U'(y,j)$ for every $j\in N(y)$, then society must rank $x$ and $y$ in the same way at $R$ and $R'$. We again require $(X,\suc_R,\circ)$ to be extensive at every profile (Extensive Social Preference).
\par\Needspace{6\baselineskip}
We call $f$ a \emph{signed weighted utilitarian rule} if there is a nonzero vector of weights $c\in\R^{\mathcal N}$ such that
\begin{equation}\label{eq:pop-weighted}
 x\suc_Ry
 \quad\Longleftrightarrow\quad
 \sum_{i\in N(x)}c_i\,U(x,i)\ \ge\ \sum_{j\in N(y)}c_j\,U(y,j),
\end{equation}
for any $R\in D$, any additive representation $U$ of $R$, and any $x,y\in X$. We allow negative and zero weights. We use the same weight $c_i$ for individual $i$ across all alternatives and profiles. If we multiply $U$ by a positive constant, we multiply both finite sums by the same constant.

We call $f$ an \emph{imposed rule} if it assigns the same extensive ordering to every profile.

\begin{theorem}
\label{thm:pop-main}
On the Interpersonal Extensive Domain, a generalized social welfare function satisfies Interpersonal Ratio IIA and Extensive Social Preference if and only if it is imposed or signed weighted utilitarian.  The two classes are disjoint, and the weights of a signed weighted utilitarian rule are unique up to a common positive factor.
\end{theorem}

To prove Theorem~\ref{thm:pop-main}, we first apply Theorem~\ref{thm:main} to alternatives in which only $i$ exists, for each $i\in\mathcal N$. We then compare alternatives involving different individuals to determine their relative weights when the rule is not imposed (Section~\ref{app:pop-proof} of the Appendix).

We apply Weak Pareto only to pairs $x,y$ with $N(x)=N(y)$. If everyone in that population is strictly better off in $x$ than in $y$, society must strictly prefer $x$ to $y$. In Section~\ref{app:pop-selection} of the Appendix, we show that a rule in Theorem~\ref{thm:pop-main} satisfies Weak Pareto if and only if it is weighted utilitarian with $c_i>0$ for every $i\in\mathcal N$.

In the fixed-population model, society follows one individual's ordering or its reverse if the rule is not imposed (Theorem~\ref{thm:main}). In the variable-population model, we can assign nonzero weights to one or more individuals (Theorem~\ref{thm:pop-main}). If $c_i$ is the only nonzero weight, we assign $c_iU(x,i)$ to $x$ when $i\in N(x)$ and zero otherwise. We cannot attribute the difference between the two classifications to interpersonal comparisons alone, since we also change the population structure and the preference domain.

Consider a signed weighted utilitarian rule for which society strictly prefers $x$ to $y$ at some profile. By \citet[Lemma~7]{Nebel2024}, we can choose another profile and representation in which each atom in $x$ or $y$ has the negative of its original utility. Society then strictly prefers $y$ to $x$ by \eqref{eq:pop-weighted}. Thus, as in Theorem~\ref{thm:allornothing}, only an imposed rule can rank $x$ strictly above $y$ at every profile. A zero weight, however, can lead to indifference at every profile. If $c_i=0$ and $a$ is an atom in which only $i$ exists, society is always indifferent between $a$ and $a\circ a$.

\section{Relation to classical Pareto-free results}\label{sec:comparison}

In Table~\ref{tab:comparison}, we compare Theorems~\ref{thm:main} and~\ref{thm:pop-main} with earlier results on social choice without Pareto.

\begin{table}[ht]
\centering
\caption{Pareto-free Arrow-type results}\label{tab:comparison}
\small
\renewcommand{\arraystretch}{1.1}
\begin{tabular}{@{}P{0.22\textwidth}P{0.36\textwidth}P{0.34\textwidth}@{}}
\toprule
\textbf{Result} & \textbf{Model and assumptions} & \textbf{Conclusion} \\
\midrule
\citet{Murakami1968} & Ordinal preferences, every triple free, Arrow's IIA, Strict NI & Weak Pareto or Inverse Weak Pareto, hence dictatorship or inverse dictatorship \\
\midrule[0.3pt]
\citet{MalawskiZhou1994} & Ordinal preferences, every triple free, Arrow's IIA, NI, non-nullness & Weak Pareto or Inverse Weak Pareto \\
\midrule[0.3pt]
\citet{Wilson1972} & Unrestricted ordinal domain, Arrow's IIA, NI & Null, dictatorial, or inversely dictatorial \\
\midrule[0.3pt]
\citet{Wilson1972} & Unrestricted ordinal domain, Arrow's IIA, no NI requirement & Society ranks groups of alternatives in a fixed order but may vary its ranking within a group \\
\midrule[0.3pt]
\citet{Border1983} & At least two private goods, finitely many traders, classical preferences, strictly positive bundles, Arrow's IIA, NI for pairs of allocations in which each trader gains some goods and loses others & Null, dictatorial, or inversely dictatorial \\
\midrule[0.3pt]
\citet{Campbell1992} & Private goods, finitely many individuals, classical individual preferences, Arrow's IIA, continuous social preferences, no NI requirement & Constant, strongly dictatorial, or strongly inversely dictatorial \\
\midrule[0.6pt]
This paper, Theorem~\ref{thm:main}\par\emph{Fixed population} & Extensive Domain (a separate utility scale for each individual), Ratio IIA, Extensive Social Preference, no NI requirement & Imposed, strongly dictatorial, or strongly inversely dictatorial \\
\midrule[0.3pt]
This paper, Theorem~\ref{thm:pop-main}\par\emph{Variable population} & Interpersonal Extensive Domain (a common utility scale), Interpersonal Ratio IIA, Extensive Social Preference, no NI requirement & Imposed or signed weighted utilitarian \\
\bottomrule
\end{tabular}
\end{table}

With unrestricted domain and Arrow's IIA, we can have $x\succp_R y$ at every profile $R$ but $y\succp_P z$ and $z\succp_Q y$ at two profiles $P,Q$ \citep{Wilson1972,MosselTamuz2012}. Suppose $f$ satisfies Ratio IIA and Extensive Social Preference on the Extensive Domain. If there exist $x,y\in X$ with $x\succp_R y$ for every $R\in D$, then $f$ is an imposed rule (Theorem~\ref{thm:allornothing}).

By requiring continuous social preferences, \citet{Campbell1989} extends the result of \citet{Border1983} to allocations in which some individuals receive the zero bundle. \citet{Campbell1992} retains continuity but drops NI. In that private-goods model, as in Theorem~\ref{thm:main}, if society ranks a pair differently across profiles, it must follow or reverse one individual's entire ordering, including indifferences.

\citet{HollidayKelley2020} show that if every triple is free and a social welfare function satisfies Arrow's IIA, then Strict NI is equivalent to NI together with non-nullness. For the rules in Theorem~\ref{thm:main}, we use Strict NI$_D$ because society is always indifferent between alternatives with the same multiplicity vector. If we add Strict NI$_D$, or equivalently require NI and exclude the null rule, we recover the conclusion of \citet{Murakami1968} and \citet{MalawskiZhou1994} that each rule satisfies Weak Pareto or Inverse Weak Pareto (Corollary~\ref{cor:wilson}).

\citet[Theorem~3]{Nebel2024} uses Weak Pareto, Ratio IIA, and Extensive Social Preference to establish Semistrong Pareto and hence Pareto Indifference.\footnote{\textbf{Semistrong Pareto.} For any $x,y\in X$ and $R\in D$, if $xR_i y$ for every $i\in N$, then $x\suc_Ry$. \textbf{Pareto Indifference.} For any $x,y\in X$ and $R\in D$, if $xI_i y$ for every $i\in N$, then $x\ind_Ry$. See \citet[Section~3.1 and Appendix~B]{Nebel2024}.} By \citet[Theorem~1]{Nebel2024}, we can then rank alternatives at every profile using a single ordering of utility vectors. In our fixed-population classification (Theorem~\ref{thm:main}), we also allow imposed rules that violate Pareto Indifference. For example, society may strictly prefer $x$ to $y$ even when everyone is indifferent between them.

In their proofs of strong dictatorship for ratio-scale measurable utilities, \citet{TsuiWeymark1997} and \citet{Nebel2023} use continuity to show that society preserves the dictator's indifferences. We use the Archimedean Axiom for this step in Theorem~\ref{thm:strong}.

Of the rules in our fixed-population classification, only strong dictatorships satisfy Weak Pareto (Corollary~\ref{cor:nebel}). Of the rules in our variable-population classification, only weighted utilitarian rules with strictly positive weights satisfy Weak Pareto (Section~\ref{app:pop-selection} of the Appendix).

\clearpage
\appendix
\renewcommand{\thesubsection}{\arabic{subsection}}
\renewcommand{\theHsubsection}{appendix.\arabic{subsection}}
\section*{Appendix}\label{app:population}

We specify the variable-population model of Section~\ref{sec:population} and prove Theorem~\ref{thm:pop-main}. We then show why Weak Pareto requires a strictly positive weight for every individual.

\subsection{The interpersonal model}\label{app:pop-model}

Let $\mathcal N=\{1,2,\ldots\}$ be the set of potential individuals. A \emph{population} is a finite, nonempty subset of $\mathcal N$. We write $\mathcal P$ for the set of populations. For each $i\in\mathcal N$, let $A_i$ be the set of atoms in which only $i$ exists. Each $A_i$ contains at least three atoms. The sets $A_i$ are pairwise disjoint, and we write $\mathcal A:=\bigcup_i A_i$.

As in Section~\ref{sec:model}, each alternative $x$ has a nonzero multiplicity vector $\mu_x\in\Z_+^{(\mathcal A)}$ with finite support, and $\mu_{x\circ y}=\mu_x+\mu_y$. We do not require concatenation to be commutative, so distinct alternatives may have the same multiplicity vector. The population of $x$ is
\[
 N(x):=\{i\in\mathcal N:\ \mu_x(a)>0\text{ for some }a\in A_i\}\in\mathcal P,
 \qquad N(x\circ y)=N(x)\cup N(y).
\]
Write $X_N:=\{x:N(x)=N\}$. In particular, $X_{\{i\}}$ is the set of alternatives in which only $i$ exists. A \emph{life} is a pair $(x,i)$ with $i\in N(x)$. Let $L$ be the set of lives.

An \emph{interpersonal profile} $R$ is an ordering of $L$. We denote its strict and indifference parts by $P$ and $I$, respectively. Following \citet[Section~4]{Nebel2024}, we define the \emph{Interpersonal Extensive Domain} $D$ as the set of all interpersonal profiles that satisfy the following three conditions.
\begin{enumerate}[label=(\roman*)]
\item \emph{Matching.} Any two lives $(x,i),(y,j)$ can be matched by lives $(x',k),(y',k)$ of one individual, with $(x',k)I(x,i)$ and $(y',k)I(y,j)$.  If $i=j$, we also require $(x\circ y,i)I(x'\circ y',k)$ for every match.
\item \emph{Irrelevance of Nonexistence.} If $i\in N(x)\setminus N(y)$, then $(x\circ y,i)I(x,i)$.
\item \emph{Extensive welfare measurement.} We can choose an operation $\oplus:L\times L\to L$ for which $(L,R,\oplus)$ is extensive and, for any two lives $(x,i),(y,j)$, we have $(x,i)\oplus(y,j)=(x'\circ y',k)$ for some match $(x',k),(y',k)$ as in (i).
\end{enumerate}

For each $R\in D$, fix an operation $\oplus_R$ as in (iii). By \citet[Theorem~3.1]{Krantz1971}, we can represent $(L,R,\oplus_R)$ by an additive utility function $U:L\to\R$, unique up to a common positive scale factor for all individuals. Let $\mathcal U_R$ denote the set of additive representations of $(L,R,\oplus_R)$. For $U\in\mathcal U_R$, write $U(x,i)$ for $U((x,i))$. For any $(x,i),(y,j)\in L$, we have
\begin{equation}\label{eq:pop-representation}
 (x,i)R(y,j)\ \Longleftrightarrow\ U(x,i)\ge U(y,j),
 \qquad
 U(x,i)=\sum_{a\in A_i}\mu_x(a)\,U(a,i).
\end{equation}
For $a\in A_i$, let $g_U(a):=U(a,i)$. If we multiply $U$ by $k>0$, we rescale the atom utilities of all individuals by the same factor, so $g_{kU}=k g_U$. For $w\in X_{\{i\}}$, we abbreviate $U(w,i)$ to $U(w)$.

We now show why only atoms in $A_i$ contribute to $U(x,i)$ in \eqref{eq:pop-representation}, following \citet[Lemma~4]{DoiOkamoto2026}. If $i\in N(x)\cap N(y)$, then $(x\circ y,i)I((x,i)\oplus_R(y,i))$ by Matching. By additivity, $U(x\circ y,i)=U(x,i)+U(y,i)$. If $i\in N(x)$ and $a\notin A_i$ is an atom, then $U(x\circ a,i)=U(x,i)$ by Irrelevance of Nonexistence. Let $x=a_1\circ\cdots\circ a_m$ and fix $i\in N(x)$. Starting with $x$, append $a_1,\ldots,a_m$ one at a time. Since $i$ exists at every step, we have
\[
 U(x\circ x,i)
 =U(x,i)+\sum_{r:a_r\in A_i}U(a_r,i).
\]
Since $U(x\circ x,i)=2U(x,i)$, we obtain the formula for $U(x,i)$ in \eqref{eq:pop-representation} by subtracting $U(x,i)$ from both sides.

By \citet[Lemma~7]{Nebel2024}, we can assign utilities arbitrarily to any finite set of atoms. For any finite $B\subseteq\mathcal A$ and any $g:B\to\R$, we can choose $R\in D$ and $U\in\mathcal U_R$ with $U(a,i)=g(a)$ for each $i\in\mathcal N$ and each $a\in B\cap A_i$.

To extend $g$ to all atoms, let $H$ be the set of finite sums of values in $g(B)$, allowing repetitions and including the empty sum. Since $H^2$ is countable and only finitely many individuals have atoms in $B$, we can choose a different individual $i$ with $A_i\cap B=\varnothing$ for each $(s,t)\in H^2$. Assign $s$ and $t$ to two distinct atoms in $A_i$. Assign zero to all remaining atoms and use \eqref{eq:pop-representation} to define utilities on $L$.

For any two lives with utilities $s,t\in H$, we can find a match using the two atoms of the individual chosen for $(s,t)$. In any match, we preserve the sum of the utilities. Hence Matching holds. By \eqref{eq:pop-representation}, we also have Irrelevance of Nonexistence and additivity on lives.

A generalized social welfare function $f$ assigns a social ordering $\suc_R$ on $X$ to each $R\in D$. We use the definitions of imposed and signed weighted utilitarian rules in Section~\ref{sec:population}.

\par\medskip\noindent\textbf{Generalized Utility IIA.} For any $R,R'\in D$, $U\in\mathcal U_R$, $U'\in\mathcal U_{R'}$, and $x,y\in X$, if $U(x,i)=U'(x,i)$ for every $i\in N(x)$ and $U(y,j)=U'(y,j)$ for every $j\in N(y)$, then $x\suc_Ry$ if and only if $x\suc_{R'}y$.

By \citet[Proposition~5]{Nebel2024}, a rule on the Interpersonal Extensive Domain satisfies Generalized Utility IIA if and only if it satisfies Interpersonal Ratio IIA. We use Generalized Utility IIA in the proof of Theorem~\ref{thm:pop-main}.

\par\medskip\noindent\textbf{Extensive Social Preference.} For any $R\in D$, $(X,\suc_R,\circ)$ is an extensive structure.

For each $R\in D$, choose an additive representation $V_R$ of $\suc_R$, unique up to multiplication by a positive constant. Write $\nu_R(a)=V_R(a)$ for the social weight of atom $a\in\mathcal A$. As in \eqref{eq:socialhom}, we have $V_R(x)=\sum_a\mu_x(a)\nu_R(a)$.

\subsection{Reduction to one individual}

Fix $i\in\mathcal N$. To apply Theorem~\ref{thm:main} with $n=1$, we first restrict the social ordering to the alternatives in which only $i$ exists.

\begin{lemma}\label{lem:pop-restriction}
Suppose $f$ satisfies Generalized Utility IIA and Extensive Social Preference.  For each $i\in\mathcal N$ exactly one of the following holds for all $R\in D$, all $U\in\mathcal U_R$, and all $x,y\in X_{\{i\}}$:
\begin{enumerate}[label=(\roman*)]
 \item[$(0)$] the restriction of $\suc_R$ to $X_{\{i\}}$ is the same extensive ordering at every profile;
 \item[$(+)$] $x\suc_Ry$ if and only if $U(x,i)\ge U(y,i)$;
 \item[$(-)$] $x\suc_Ry$ if and only if $U(x,i)\le U(y,i)$.
\end{enumerate}
In case $(0)$, fix an additive representation of the social ordering on $X_{\{i\}}$ and let $\nu_i^0\in\R^{A_i}$ denote its values on the atoms in $A_i$.

For any $R\in D$ and $U\in\mathcal U_R$, there exists $\lambda_i(R,U)>0$ such that
\[
 \nu_R|_{A_i}=
 \begin{cases}
  \lambda_i(R,U)\nu_i^0 & \text{in case }(0),\\
  \lambda_i(R,U)g_U|_{A_i} & \text{in case }(+),\\
  -\lambda_i(R,U)g_U|_{A_i} & \text{in case }(-).
 \end{cases}
\]
\end{lemma}

\begin{proof}
Fix $i$ and take any $x,y\in X_{\{i\}}$. Since only $i$ exists in $x$ and $y$, we need only $g_U|_{A_i}$ to compute $U(x,i)$ and $U(y,i)$. Take $R,R'\in D$, $U\in\mathcal U_R$, and $U'\in\mathcal U_{R'}$. Suppose $U(\cdot,i)$ and $U'(\cdot,i)$ represent a common ordering on $X_{\{i\}}$. We can multiply $U'$ on all of $L$ by a positive constant so that $U'(z,i)=U(z,i)$ for every $z\in X_{\{i\}}$. By Generalized Utility IIA, $x\suc_R y$ if and only if $x\suc_{R'}y$. Thus the social ordering on $X_{\{i\}}$ depends only on how $i$ ranks the alternatives in $X_{\{i\}}$.

We can realize any extensive ordering of $X_{\{i\}}$, even when $A_i$ is infinite. Take any $g:A_i\to\R$ and any $a_0\in A_i$. We set $U(a,i)=g(a)$ for $a\in A_i$ and $U(a,j)=g(a_0)$ for $j\ne i$ and $a\in A_j$. We extend $U$ to $L$ by \eqref{eq:pop-representation} and let $R$ be the ordering represented by $U$. For any $(x,j)\in L$, we choose $x'$ with $(x,j)I(x',i)$. If $j=i$, we take $x'=x$. If $j\ne i$, let $m=\sum_{a\in A_j}\mu_x(a)\ge1$. Since $U(x,j)=m g(a_0)=U(ma_0,i)$, we can take $x'=ma_0$. Thus for any $(x,j),(y,k)\in L$, we can choose $x',y'$ with $(x,j)I(x',i)$ and $(y,k)I(y',i)$. Now suppose $(x,j)I(x',k)$ and $(y,j)I(y',k)$. By \eqref{eq:pop-representation},
\[
 U(x\circ y,j)
 =U(x,j)+U(y,j)
 =U(x',k)+U(y',k)
 =U(x'\circ y',k).
\]
We conclude that $(x\circ y,j)I(x'\circ y',k)$. Thus $R$ satisfies Matching. By \eqref{eq:pop-representation}, $R$ satisfies Irrelevance of Nonexistence, and $U$ is additive for any choice of matches in (iii). Hence $R\in D$.

For any extensive ordering $T$ on $X_{\{i\}}$, let $f_i(T):=f(R)|_{X_{\{i\}}}$, where $U(\cdot,i)$ represents $T$ for some $U\in\mathcal U_R$. As shown in the first paragraph, $f_i(T)$ does not depend on the choice of $R$. By Generalized Utility IIA, $x\suc_R y\Leftrightarrow x\suc_{R'}y$ if $U(z,i)=U'(z,i)$ for $z\in\{x,y\}\subseteq X_{\{i\}}$. Since any additive utility on $X_{\{i\}}$ extends to $L$, $f_i$ satisfies Utility IIA. As $X_{\{i\}}$ is closed under concatenation, $f_i$ satisfies Extensive Social Preference. Applying Theorem~\ref{thm:main} to $f_i$ with $n=1$ and atom set $A_i$, we obtain an imposed rule $(0)$, a strong dictatorship $(+)$, or a strong inverse dictatorship $(-)$.

By uniqueness up to positive scale, $\nu_R|_{A_i}$ is a positive multiple of $\nu_i^0$ if $f_i$ is imposed. For $(+)$ and $(-)$, we use $g_U|_{A_i}$ and $-g_U|_{A_i}$, respectively, in place of $\nu_i^0$.
\end{proof}

\begin{lemma}\label{lem:pop-pinning}
Suppose that $f$ satisfies Generalized Utility IIA and Extensive Social Preference. Let $i,j\in\mathcal N$ be distinct, and let $w\in X_{\{i\}}$ and $w'\in X_{\{j\}}$. Take any $R,R'\in D$, $U\in\mathcal U_R$, and $U'\in\mathcal U_{R'}$. Suppose that $U(w)=U'(w)$ and $U(w')=U'(w')$. Then $\operatorname{sgn}V_R(w)=\operatorname{sgn}V_{R'}(w)$. Moreover, if $V_R(w)V_R(w')\ne0$, then $V_{R'}(w)V_{R'}(w')\ne0$ and
\[
 \frac{V_R(w)}{V_R(w')}
 =\frac{V_{R'}(w)}{V_{R'}(w')}.
\]
\end{lemma}

\begin{proof}
For any positive integers $m,n$, we have $N(mw)=\{i\}$ and $N(nw')=\{j\}$. By additivity, $U(mw,i)=mU(w)$ and $U(nw',j)=nU(w')$. At $mw\circ nw'$, the utility vector for $\{i,j\}$ is $(mU(w),nU(w'))$. Since $U(w)=U'(w)$ and $U(w')=U'(w')$, by Generalized Utility IIA, $x\suc_R y$ if and only if $x\suc_{R'}y$ for any $x,y$ of the forms $mw$, $nw'$, or $mw\circ nw'$.

For $V\in\{V_R,V_{R'}\}$, by additivity we have $V(2w)-V(w)=V(w)$ and $V(2w')-V(w')=V(w')$. By Generalized Utility IIA,
\[
 \operatorname{sgn}V_R(w)=\operatorname{sgn}V_{R'}(w),
 \qquad
 \operatorname{sgn}V_R(w')=\operatorname{sgn}V_{R'}(w').
\]
Hence, if $V_R(w)V_R(w')\ne0$, then $V_{R'}(w)V_{R'}(w')\ne0$.

Suppose first that $V_R(w),V_R(w')>0$. Then $V_{R'}(w),V_{R'}(w')>0$. Comparing $mw$ with $nw'$, we have $mV(w)-nV(w')\ge0$ if and only if $V(w)/V(w')\ge n/m$. By Generalized Utility IIA, for any positive integers $m,n$,
\[
 \frac{V_R(w)}{V_R(w')}\ge\frac{n}{m}
 \quad\Longleftrightarrow\quad
 \frac{V_{R'}(w)}{V_{R'}(w')}\ge\frac{n}{m}.
\]
Thus $V_R(w)/V_R(w')=V_{R'}(w)/V_{R'}(w')$. Otherwise, we could choose $n/m$ strictly between the two ratios.

If $V_R(w)>0>V_R(w')$, we compare $mw\circ nw'$ with $m'w$ for $m>m'\ge1$. Since $V(w')<0$, we have $(m-m')V(w)+nV(w')\ge0$ if and only if $-V(w)/V(w')\ge n/(m-m')$. We can express any positive rational number as $n/(m-m')$. By Generalized Utility IIA and the density of the rationals, $V_R(w)/V_R(w')=V_{R'}(w)/V_{R'}(w')$. If $V_R(w)<0$, apply the preceding argument to $-V_R$ and $-V_{R'}$. Negating $V$ leaves $V(w)/V(w')$ unchanged.
\end{proof}

\subsection{Proof of the classification}\label{app:pop-proof}

\begin{proof}[Proof of Theorem~\ref{thm:pop-main}]
\emph{Sufficiency.} An imposed rule satisfies Generalized Utility IIA and Extensive Social Preference because it assigns a fixed extensive ordering. Suppose $f$ is signed weighted utilitarian. Take any $R,R'\in D$, $U\in\mathcal U_R$, $U'\in\mathcal U_{R'}$, and $x,y\in X$. If $U(x,i)=U'(x,i)$ for every $i\in N(x)$ and $U(y,j)=U'(y,j)$ for every $j\in N(y)$, then by \eqref{eq:pop-weighted}, $x\suc_R y$ if and only if $x\suc_{R'}y$. Hence $f$ satisfies Generalized Utility IIA. By \eqref{eq:pop-representation}, the social utility function $V_R(x)=\sum_{i\in N(x)}c_iU(x,i)$ is additive. Thus $f$ satisfies Extensive Social Preference.

We next show that $f$ is not an imposed rule. For any $i$ with $c_i\ne0$ and any $a\in A_i$, we have $V_R(a\circ a)-V_R(a)=c_iU(a,i)$. By \citet[Lemma~7]{Nebel2024}, there exist $R,R'\in D$, $U\in\mathcal U_R$, and $U'\in\mathcal U_{R'}$ with $c_iU(a,i)>0$ and $c_iU'(a,i)<0$. Hence $a\circ a\succp_R a$ and $a\succp_{R'}a\circ a$.

To prove uniqueness up to a common positive factor, suppose $c$ and $d$ represent $f$. For any $i$ and $a\in A_i$, we obtain $\operatorname{sgn}c_i=\operatorname{sgn}d_i$ by comparing $a\circ a$ with $a$ when $U(a,i)=1$. Fix $i_0$ with $c_{i_0}\ne0$. For any $j\ne i_0$, $a\in A_{i_0}$, and $b\in A_j$, we can choose $R\in D$ and $U\in\mathcal U_R$ with $U(a,i_0)=U(b,j)=1$ by \citet[Lemma~7]{Nebel2024}. By uniqueness of additive representations of $f(R)$ up to scale, $d_{i_0}=tc_{i_0}$ and $d_j=tc_j$ for some $t>0$. Thus $d_j=(d_{i_0}/c_{i_0})c_j$ for every $j\ne i_0$, with $d_{i_0}/c_{i_0}>0$.

\emph{Necessity.} Suppose that $f$ satisfies Generalized Utility IIA and Extensive Social Preference. We use the case labels $0$, $+$, and $-$ in Lemma~\ref{lem:pop-restriction} to denote each individual's \emph{type}. We call $(R,U)$ a \emph{represented profile} if $R\in D$ and $U\in\mathcal U_R$. For each $R$, we fix $V_R$ independently of the choice of $U\in\mathcal U_R$.

We say that individual $i$ is \emph{active} at $R$ if $\nu_R(a)\ne0$ for some $a\in A_i$. By Lemma~\ref{lem:pop-restriction}, an individual $i$ of type $0$ is active at $R$ if and only if $\nu_i^0\ne0$. An individual $i$ of type $+$ or $-$ is active at $R$ if and only if $g_U|_{A_i}\ne0$.

For any individual $i$ active at $R$, we can uniquely determine $\lambda_i(R,U)$ from any atom $a\in A_i$ with $\nu_R(a)\ne0$. If $\nu_R(a)=0$ for every $a\in A_i$, then the equality in Lemma~\ref{lem:pop-restriction} holds for any $\lambda_i(R,U)>0$. We consider $\lambda_i(R,U)/\lambda_j(R,U)$ only when $i$ and $j$ are active at $R$.

\smallskip
\noindent\emph{Step 1. Ratios of scale factors across profiles.}
Fix $i\ne j$. Take any two represented profiles $(R_1,U_1)$ and $(R_2,U_2)$ at which $i$ and $j$ are active. We show that
\begin{equation}\label{eq:pop-ratio}
 \frac{\lambda_i(R_1,U_1)}{\lambda_j(R_1,U_1)}
 =\frac{\lambda_i(R_2,U_2)}{\lambda_j(R_2,U_2)}.
\end{equation}
First take represented profiles $(R,U),(R',U')$, $w\in X_{\{i\}}$, and $w'\in X_{\{j\}}$ with $V_R(w)V_R(w')\ne0$. For $\ell\in\mathcal N$ and $z\in X_{\{\ell\}}$, let $k_{\ell,U}(z)=\sum_{a\in A_\ell}\mu_z(a)\nu_\ell^0(a)$ if $\ell$ has type $0$. For type $+$, let $k_{\ell,U}(z)=U(z)$. For type $-$, let $k_{\ell,U}(z)=-U(z)$. By Lemma~\ref{lem:pop-restriction}, $V_R(z)=\lambda_\ell(R,U)k_{\ell,U}(z)$. Suppose $U(w)=U'(w)$ and $U(w')=U'(w')$. Then $k_{i,U}(w)=k_{i,U'}(w)\ne0$ and $k_{j,U}(w')=k_{j,U'}(w')\ne0$. By Lemma~\ref{lem:pop-pinning},
\[
 \frac{\lambda_i(R,U)}{\lambda_j(R,U)}
 =\frac{V_R(w)}{V_R(w')}\frac{k_{j,U}(w')}{k_{i,U}(w)}
 =\frac{V_{R'}(w)}{V_{R'}(w')}\frac{k_{j,U'}(w')}{k_{i,U'}(w)}
 =\frac{\lambda_i(R',U')}{\lambda_j(R',U')}.
\]

Since $i$ and $j$ are active at $R_1$ and $R_2$, we can choose $a,a_2\in A_i$ and $b,b_2\in A_j$ with $V_{R_1}(a)V_{R_1}(b)\ne0$ and $V_{R_2}(a_2)V_{R_2}(b_2)\ne0$. Since $|A_i|,|A_j|\ge3$, we can choose $a''\in A_i\setminus\{a,a_2\}$ and $b''\in A_j\setminus\{b,b_2\}$. For positive integers $p,q$, let $\hat w:=a_2\circ(pa'')$ and $\hat w':=b_2\circ(qb'')$. By \citet[Lemma~7]{Nebel2024}, for any $p,q$ there exists a represented profile $(R_3,U_3)$ with $U_3(z)=U_1(z)$ for $z\in\{a,b,a_2,b_2\}$ and
\[
 U_3(a'')=U_2(a'')+\tfrac1p\bigl(U_2(a_2)-U_1(a_2)\bigr),
 \qquad
 U_3(b'')=U_2(b'')+\tfrac1q\bigl(U_2(b_2)-U_1(b_2)\bigr).
\]
By additivity, $U_3(\hat w)=U_2(\hat w)$ and $U_3(\hat w')=U_2(\hat w')$. At $R_2$, we have
\[
 V_{R_2}(\hat w)=\lambda_i(R_2,U_2)
 \bigl(k_{i,U_2}(a_2)+p\,k_{i,U_2}(a'')\bigr).
\]
If $k_{i,U_2}(a'')=0$, then $V_{R_2}(\hat w)\ne0$ for every $p$ because $k_{i,U_2}(a_2)\ne0$. If $k_{i,U_2}(a'')\ne0$, we need only avoid $p=-k_{i,U_2}(a_2)/k_{i,U_2}(a'')$. Similarly, at most one positive integer $q$ satisfies $V_{R_2}(\hat w')=0$. We therefore fix $p,q$ with $V_{R_2}(\hat w)V_{R_2}(\hat w')\ne0$ and then choose $(R_3,U_3)$. Applying Lemma~\ref{lem:pop-pinning} at $(R_2,U_2)$ and $(R_3,U_3)$, we get $V_{R_3}(\hat w)V_{R_3}(\hat w')\ne0$. Also, $V_{R_3}(a)V_{R_3}(b)\ne0$ since $k_{i,U_3}(a)=k_{i,U_1}(a)$ and $k_{j,U_3}(b)=k_{j,U_1}(b)$.

We apply the formula for $\lambda_i/\lambda_j$ first to $a,b$ at $(R_1,U_1)$ and $(R_3,U_3)$, then to $\hat w,\hat w'$ at $(R_3,U_3)$ and $(R_2,U_2)$. We obtain
\[
 \frac{\lambda_i(R_1,U_1)}{\lambda_j(R_1,U_1)}
 =\frac{\lambda_i(R_3,U_3)}{\lambda_j(R_3,U_3)}
 =\frac{\lambda_i(R_2,U_2)}{\lambda_j(R_2,U_2)},
\]
which proves \eqref{eq:pop-ratio}.

\smallskip
\noindent\emph{Step 2. Restrictions on individuals of type $0$.}
Let $j$ be an individual of type $+$ or $-$, and let $i$ be an individual of type $0$. We show that $\nu_i^0=0$. Suppose $\nu_i^0\ne0$. Choose $R$ at which $j$ is active, $U\in\mathcal U_R$, and $k>0$ with $k\ne1$. Since $U$ and $kU$ represent $R$, we compare $(R,U)$ and $(R,kU)$ using the representation $V_R$ of $f(R)$ fixed before Step~1. By Lemma~\ref{lem:pop-restriction}, $\lambda_i(R,kU)=\lambda_i(R,U)$ since $\nu_i^0\ne0$. Since $j$ is active at $R$, there exists $a\in A_j$ with $g_U(a)\ne0$. By Lemma~\ref{lem:pop-restriction}, $\lambda_j(R,kU)g_{kU}(a)=\lambda_j(R,U)g_U(a)$. Substituting $g_{kU}(a)=kg_U(a)$ and dividing by $kg_U(a)$, we obtain $\lambda_j(R,kU)=\lambda_j(R,U)/k$. Since $k\ne1$ and $\lambda_i(R,U)/\lambda_j(R,U)>0$, we have
\[
 \frac{\lambda_i(R,kU)}{\lambda_j(R,kU)}
 =k\,\frac{\lambda_i(R,U)}{\lambda_j(R,U)}
 \ne\frac{\lambda_i(R,U)}{\lambda_j(R,U)}.
\]
Since $i$ and $j$ are active at $R$, we can apply \eqref{eq:pop-ratio} to $(R,kU)$ and $(R,U)$. We then have
\[
 \frac{\lambda_i(R,kU)}{\lambda_j(R,kU)}
 =\frac{\lambda_i(R,U)}{\lambda_j(R,U)},
\]
contradicting the preceding inequality. Hence $\nu_i^0=0$.

\smallskip
\noindent\emph{Step 3. Classification of $f$.}
Suppose that every individual has type $0$, and let $S:=\{i\in\mathcal N:\nu_i^0\ne0\}$. If $S=\varnothing$, then $\nu_R=0$ for every $R\in D$ and $f$ is null. Suppose $S\ne\varnothing$. Then each $i\in S$ is active at every profile. For any $i,j\in S$ and any represented profile $(R,U)$, let $\rho_{ij}:=\lambda_i(R,U)/\lambda_j(R,U)$. By Step~1, $\rho_{ij}$ is independent of $(R,U)$. By definition, $\rho_{ii}=1$ and $\rho_{ij}\rho_{jk}=\rho_{ik}$ for any $i,j,k\in S$. Take any $i_0\in S$ and let $\lambda_i:=\rho_{ii_0}$ for any $i\in S$. We extend each $\nu_i^0$ to $\mathcal A$ by defining $\nu_i^0(a)=0$ for $a\notin A_i$. For any $(R,U)$,
\[
 \nu_R=\lambda_{i_0}(R,U)\sum_{i\in S}\lambda_i\nu_i^0.
\]
Since $\lambda_{i_0}(R,U)>0$ and $\sum_{i\in S}\lambda_i\nu_i^0$ is independent of $(R,U)$, we have $f(R)=f(R')$ for any $R,R'\in D$. Hence $f$ is an imposed rule. Now suppose that the set $S$ of individuals of type $+$ or $-$ is nonempty. By Step~2, $\nu_i^0=0$ for every $i\notin S$. For distinct $i,j\in S$, define $\rho_{ij}$ as the ratio $\lambda_i(R,U)/\lambda_j(R,U)$ at any represented profile where $i$ and $j$ are active. Let $\rho_{ii}=1$. By Step~1, the choice of represented profile does not affect $\rho_{ij}$. For any finite subset of $S$, we can assign utility $ 1$ to one atom of each member at a single profile by \citet[Lemma~7]{Nebel2024}. In particular, for any $i,j,k\in S$, we can evaluate all three ratios at a profile where all three individuals are active. Hence $\rho_{ij}\rho_{jk}=\rho_{ik}$.

Take any $i_0\in S$ and let $\lambda_i:=\rho_{ii_0}$ for $i\in S$. We define $c_i=\lambda_i$ if $i$ has type $+$, $c_i=-\lambda_i$ if $i$ has type $-$, and $c_i=0$ if $i\notin S$. If $j$ is active at $R$, then by Step~1, $\lambda_i(R,U)/\lambda_i=\lambda_j(R,U)/\lambda_j$ for each active $i$. Let $t_{R,U}=\lambda_j(R,U)/\lambda_j$. For each active $i$ we have $\nu_R|_{A_i}=t_{R,U}c_i\,g_U|_{A_i}$. If $\nu_R(a)=0$ for every $a\in A_i$, then $c_i\,g_U|_{A_i}=0$ as well. If no one is active, we may therefore choose any $t_{R,U}>0$. For each $i$, extend $g_U|_{A_i}$ by zero outside $A_i$. We conclude that
\[
 \nu_R=t_{R,U}\sum_i c_i\,g_U|_{A_i}.
\]
By \eqref{eq:pop-representation},
\[
 V_R(x)=t_{R,U}\sum_{i\in N(x)}c_iU(x,i)
 \qquad\text{for every }x\in X.
\]
Since $t_{R,U}>0$, $f$ is signed weighted utilitarian by \eqref{eq:pop-weighted}.
\end{proof}

\subsection{Weak Pareto and positive weights}\label{app:pop-selection}

\par\nobreak\noindent\textbf{Weak Pareto.} For any $N\in\mathcal P$, $x,y\in X_N$, and $R\in D$, if $(x,i)P(y,i)$ for every $i\in N$, then $x\succp_Ry$.

We show that a rule in Theorem~\ref{thm:pop-main} satisfies Weak Pareto if and only if it is weighted utilitarian with $c_i>0$ for every $i$. Fix any $i\in\mathcal N$ and $a\in A_i$. Since $U(a\circ a,i)=2U(a,i)$, $i$ is better off in $a\circ a$ when $U(a,i)>0$ and in $a$ when $U(a,i)<0$. Since $U(a,i)$ can have either sign, no imposed rule satisfies Weak Pareto. For a signed weighted utilitarian rule, the difference in social values is $c_iU(a,i)$. When $U(a,i)>0$, Weak Pareto requires $c_i>0$. Since $i$ was arbitrary, we have $c_i>0$ for every $i\in\mathcal N$.

Conversely, suppose that $c_i>0$ for every $i\in\mathcal N$. Take any $N\in\mathcal P$, $x,y\in X_N$, and $R\in D$. If $(x,i)P(y,i)$ for every $i\in N$, then
\[
 \sum_{i\in N}c_iU(x,i)>\sum_{i\in N}c_iU(y,i).
\]
By \eqref{eq:pop-weighted}, $x\succp_R y$. Hence $f$ satisfies Weak Pareto.

\end{document}